\documentclass{article}
\usepackage{graphicx} 
\usepackage{xcolor}
\usepackage[T1]{fontenc}
\usepackage[a4paper,top=1.5cm,bottom=1.5cm,left=2cm,right=2cm]{geometry}
\usepackage{url}
\usepackage{tabularx}
\usepackage{array}
\usepackage{booktabs}

\title{A Framework for Transparent, Community-driven FAIRness Assessment and Assistance}

\author{
Daniel Garijo,$^{1,\dagger}$ \and 
Esteban González-Guardia,$^{1}$ \and
Pablo Alarcón-Moreno,$^{2}$ \and 
Sara Curiel Manzanas,$^{2}$ \and
Susanna-Assunta Sansone,$^{3}$ \and
Allyson L. Lister,$^{3}$ \and 
Milo Thurston,$^{3}$ \and 
Ramon Granell,$^{3}$ \and 
Prakhyat Gailani,$^{3}$\and 
John Shepherdson,$^{4}$ \and 
Andres Tabima Romero,$^{5}$ \and 
Tomasz Miksa,$^{5}$ \and
Jason Partridge,$^{6}$ \and
Alban Gaignard,$^{7}$ \and 
Robert Huber,$^{8}$ \and 
Leonidas Pispiringas,$^{9}$ \and 
Renaud Duyme,$^{10}$ \and 
Elli Papadopoulou,$^{11}$ \and 
Katja Moilanen,$^{12}$ \and 
Wilko Steinhoff,$^{13}$ \and 
Mike Priddy,$^{13}$ \and 
Mark D Wilkinson$^{2,\dagger}$
}

\begin{document}
\date{}
\maketitle

\begin{center}
\small
$^{1}$ Ontology Engineering Group (OEG), Universidad Polit\'ecnica de Madrid (UPM), Madrid, Spain\\
$^{2}$ Departamento de Biotecnolog\'{i}a\-Biolog\'{i}a Vegetal, ETSI Agron\'{o}mica, Alimentaria y de Biosistemas, Centro de Biotecnología y Genómica de Plantas (CBGP, UPM-INIA/CSIC), Universidad Polit\'ecnica de Madrid, Madrid, Spain\\
$^{3}$ Oxford e-Research Centre, Department of Engineering Science, University of Oxford, Oxford, UK\\
$^{4}$ Consortium of European Social Science Data Archives, Bergen, Norway
\\
$^{5}$ TU Wien \& SBA Research, Austria \\
$^{6}$ Bodleian Libraries, Oxford, UK\\
$^{7}$ Institut du Thorax, CNRS, Nantes, France\\
$^{8}$ PANGAEA - University Bremen, Germany\\
$^{9}$ OpenAIRE AMKE, Greece\\
$^{10}$  European Synchrotron Radiation Facility, Grenoble, France.\\
$^{11}$ Athena Research and Innovation Center, Grece\\
$^{12}$ Finnish Social Science Data Archive. Tampere University.\\
$^{13}$ KNAW-DANS, The Hague\\
$^{\dagger}$ Corresponding author: \{daniel.garijo,mark.willkinson\}@upm.es\\
[6pt]
\end{center}

\begin{abstract}

An increasing number of funding agencies, publishers and research organizations require their beneficiaries, authors and members to comply with the FAIR Principles. Therefore, objective and customizable testing of FAIRness is necessary to assess and assist in being FAIR. While there are numerous FAIR evaluation platforms, several unresolved issues continue to undermine the credibility of their results and the transparency of their underlying methodologies. To address these challenges, the community has mobilised in a collaborative effort to develop the FAIR Assessment Interoperability Framework, presented here alongside a set of reference implementations in existing tools and registries. The framework  is both generic and extendable for different types of Digital Objects, and helps to harmonise and make transparent how FAIR testing tools should behave. Its applicability and relevance have also been assessed across different research communities, providing insights into its potential to support diverse requirements and practices. Moreover, it marks an important step towards shifting FAIR assessment from a judgemental exercise to a constructive process of actionable guidance.
\end{abstract}

\section{Introduction}
The FAIR Principles~\cite{wilkinson2016fair} - stating that datasets should be Findable, Accessible, Interoperable and Reusable - have become a cornerstone of data stewardship and increasingly a requirement of funding agencies~ \cite{gentemann2021tops, eosc2024sria}  and publishers~\cite{openaireFairData}, with the objective of achieving the goal of an  “Internet of FAIR Data and Services”~\cite{mons2017}. Since their inception, FAIR guidelines have been expanded beyond datasets to other types of Digital Objects (DOs), including software~\cite{chuehong2022fair4rs}, workflows~\cite{wilkinson2025fairworkflows}  or semantic artefacts like ontologies~\cite{garijo2021foops}.

Assessing whether a DO achieves “FAIRness” in an objective manner is challenging because the principles are general guidelines and purposely do not specify technologies or standards for their achievement~\cite{Jacobsen2020}. This has led to the proliferation of FAIR assessment tools~\cite{krans2022fair}, with more than 30 publicly available assessment platforms (as shown in \url{https://fairassist.org/tools}) each of which uses distinct assumptions, interpretations, biases and score weighting, and even distinct metadata/data harvesting pipelines that provide the raw material for the assessment. Therefore, interpreting the results of these tools, even for the same DO, presents several challenges, making them unsuitable for use in formal or consequential reviews~\cite{krans2022fair,wilkinson2022apples,candela2024fair}:

\begin{enumerate}
    \item \textbf{Heterogeneous output schemas}. The output of each assessment tool is not interoperable (and in some cases, not even machine-readable), making it difficult to interpret or compare test results from different tools, even if they assess the same DO.
    
    \item \textbf{Lack of common metrics}. The metrics (i.e., the interpretations of how each principle is measured) are often different for each assessment tool, community or DO type, making it hard to determine how different tools address a given FAIR principle. Furthermore, metrics usually lack persistent identifiers, making them challenging to find or interpret if they change over time. As a result, aligning whether two different tools reuse the same metric requires significant manual effort. 

    \item \textbf{Inconsistent coverage of the  FAIR Principles}. FAIR assessment tools often test different subsets of the FAIR Principles. Most tools are domain-agnostic, testing only FAIR features common  across disciplines. The reason is that the diversity and wealth of disciplines- and DOs-specific standards makes it difficult to assess compliance. As a result, tools often overlook Principle R1.3 which states that “(meta)data must meet domain-relevant community standards”~\cite{krans2022fair}.
    
    \item \textbf{Heterogeneous scoring algorithms}. Tools developers often couple metrics with scoring functions, based on their interpretation of the metrics. It remains challenging to determine how a community or tool represents their priorities (weights) with regards to FAIR, as these are often not publicly displayed.

\end{enumerate}

Some of these challenges have been partially tackled in existing work, or work with similar aims. For example, Wilkinson et al. \cite{wilkinson2019evaluator} emphasize the importance of metric transparency and propose harmonizing FAIR assessments through the use of maturity indicators associated with individual tests. Other work has focused on how to represent quality scores. For instance, \cite{Andersen2024} relies on Tree-Structure of Requirements to manually capture the dependencies between different metrics and scores and ease scoring comparison. Finally, some assessment tools have begun to provide structured representations of test results and metrics~\cite{Huber2026}, but have not been widely adopted so far. Therefore, a common framework that brings together these efforts and establishes shared conventions for representing, interpreting, and exchanging FAIR assessment results is still lacking.

In this paper we tackle all four challenges by presenting the community-driven development and implementation of a FAIR Interoperability Framework (FAIR-IF) and a transparent mechanism for defining FAIRness expectations and how they will be measured by different tools. Our contributions include:

\begin{itemize}
    \item \textbf{The FAIR testing resource ontology} (FTR \url{https://w3id.org/ftr}), a representation built on top of W3C standards designed for representing test results, metrics, community expectations and scoring algorithms. We also provide the means to describe guidance, in order to transform FAIR assessments away from often unhelpful purely mechanical ``FAIR scores'' towards assistance in improving the FAIRness of a resource in a contextual or even community-specific manner.
    \item \textbf{A tool ecosystem} of FTR reference implementations, including a common API specification, supporting tools for easing the creation and validation of compliant resources. The ecosystem also includes two registries for registering tests, metrics and benchmarks and nine FAIR assessment tools for different types of DOs and requirements.
    \item \textbf{An inventory} of tests, metrics and guidance used by the assessment tools, illustrated through its active use across different DO types and from four different communities of users.
\end{itemize}

The FAIR-IF demonstrates how FAIR assessment should be grounded in the expectations and needs of research communities. Our reference model and associated tests were developed collaboratively, bringing together perspectives and requirements from communities in different domains, such as Life Sciences, Social Sciences and Physics. The Framework has also been adopted and implemented by multiple assessment tools and research infrastructures, demonstrating impact and its applicability across different contexts and DOs. Furthermore, it recognizes that FAIR assessment must evolve alongside the concept of FAIR itself, extending beyond traditional data deposits to encompass other types of DOs, including software~\cite{chuehong2022fair4rs}, workflows~\cite{wolf2021workflows}, repositories~\cite{dunning2017fair}, publications~\cite{wilkinson2018metrics}, and their composites, such as RO-Crates~\cite{SoilandReyes2022}.

\section{Methods}\label{sec:methods}

The objective of this work is to make FAIR assessment transparent, allowing it to be embedded into the Open Science publication space, including Data Management Planning tools, repository platforms and infrastructures aiming to increase the adoption of FAIR among their resources. In this section we first present the methodology followed to develop and validate the FTR ontology, which implements the FAIR-IF reference model. Second, we describe how we converted the FAIR assessment requirements of different communities into catalogs of representative tests and metrics.

\subsection{Developing a FAIR Assessment Reference Model}\label{sec:method_ref_model}

In order to develop an adequate representation for the FAIR-IF, we followed the Linked Open Terms (LOT) methodology~\cite{poveda2022lot}. LOT divides the development of an ontology in four main phases, i.e., requirement specification, implementation, publication and maintenance, which are further described below.

\textbf{Requirement specification}. In this phase we collected use cases and requirements from community discussions, formalizing them as competency questions (i.e., the set of questions an ontology must be able to represent~\cite{Ren2014}). The discussion started with a public invitation to FAIR assessment tool developers, in order to develop a common glossary and use case stories through meetings and platform comparison. An initial analysis of participating platforms was performed to catalogue the full range of expectations, data facets, and accompanying metadata that these tools were exhibiting. Table \ref{tab:fair_participants} provides an overview of the tools which had participants in this effort. 

\begin{table}[t]
\centering
\caption{FAIR assessment platforms involved in the initial discussion for requirements specification.}
\label{tab:fair_participants}
\begin{tabular}{|p{0.42\textwidth}|p{0.48\textwidth}|}
\hline
\textbf{Platform} & \textbf{Landing Page} \\
\hline
Consortium of European Social Science Data Archives Metadata Validator &
\url{https://cmv.cessda.eu/#!validation} \\
\hline
CLARIN Curation Dashboard &
\url{https://curation.clarin.eu/} \\
\hline
FAIR-Aware &
\url{https://fairaware.dans.knaw.nl/} \\
\hline
FAIR Champion &
\url{https://tools.ostrails.eu/champion} \\
\hline
FAIR Research Objects Assessment (FAIROS) &
\url{https://w3id.org/FAIROS/} \\
\hline
OpenAIRE Metadata  Validator &
\url{https://catalogue.openaire.eu/service/openaire.metadata_validator/overview} \\
\hline
Ontology Pitfall Scanner for FAIR (FOOPS!)&
\url{https://w3id.org/foops/} \\
\hline
Paris Astronomical Data Centre Validator &
\url{https://voparis-validation-reports.obspm.fr/} \\
\hline
\end{tabular}
\end{table}

It was quickly apparent that the different assessment platforms instantiated different subsets of FAIR elements, and moreover, that different platforms that instantiated the same element, may or may not expose it for external use or manipulation. As such, the conceptual reference model does not attempt to reflect the behaviour of any individual assessment platform, rather the conceptual model captures all concepts within the FAIR assessment space, and the relationships between these components, whether any given assessment platform implements or exposes that component or not. The granularity of the reference model does, however, allow it to be used to describe the overall behaviours of any FAIR assessment tool by, for example, imputation of functionality that can be presumed to exist in a tool, even if it is not exposed.

A collaborative working document encouraged the participants to comment on their perceived mapping of the similarities between these elements until  similar entities or concepts from the various tools were clustered. The final set of competency questions was made available in the ontology development repository (see Code Availability section), which links to the source documents and community discussions used to produce it. 

\textbf{Implementation}. The second phase delivered the first conceptualization of the ontology, based on the initial set of competency questions. The ontology was encoded in OWL with the Protege editor~\cite{Musen2015}, including the classes and properties described in the Results section. 

Our work was informed by two main existing initiatives: the quality assessment framework for Semantic Web tools proposed by Radulovic and García~\cite{radulovic2015semquare}, aligned with the W3C Data Quality Vocabulary~\cite{albertoni2020dqv}, and the Compliance Assessment Toolkit \cite{vanlieshout2024cat}, which supports policy compliance assessment against a set of metrics. We further extended and combined existing W3C vocabularies, including the Data Quality Vocabulary, the Data Catalog Vocabulary (DCAT)~\cite{perego2024dcat}, and PROV-O~\cite{lebo2013provo}, to describe quality metrics and results, catalogued resources and their metadata, and result provenance, respectively. The Semantic Science Integrated Ontology (SIO)~\cite{dumontier2014sio} was used to establish links between conceptual components and their corresponding implementations.

To ensure interoperability and reuse, we relied on established standards, including DCAT 3, and OpenAPI 3~\cite{openapi2025}, to define generic metadata models for describing and instantiating the Framework's components. All conceptual and code components are described using DCAT-based metadata. All versions of our ontology were evaluated using the Ontology Pitfall Scanner (OOPS!)\cite{poveda2014oops}, to detect inconsistencies and modeling suggestions.

\textbf{Publication}. We followed a FAIR by design approach, publishing each of the versions of our ontology online with rich metadata and a persistent identifier (\url{https://w3id.org/ftr/VERSION}, where VERSION corresponds to the version number of the ontology release e.g., \url{https://w3id.org/ftr/1.3.0}). Semantic versioning is used to tag each release. The ontology was documented using Widoco \cite{garijo2017widoco}, which renders HTML documentations for every version of the ontology. The Ontology Pitfall Scanner for FAIR (FOOPS!)\cite{garijo2021foops} was used to improve metadata descriptions and minor typos after each release.

\textbf{Maintenance}. The ontology has undergone five releases since its first release in April, 2024 (v0.0.1) (with the last major release dating from March 18th, 2026, v1.3.0), which increasingly implemented different sets of requirements. In order to capture new requirements, discussions and community agreement, we tracked all discussions in a GitHub repository, assigning issues and milestones to each release.  

After each release of the ontology, the authors of all tools who contributed to the design of FTR were asked to migrate their tools for compliance, using the validation tools described in the Results section. Two hackathons were held in order to solve developer questions, raise issues and converge in discussions towards the next releases of the ontology.

\subsection{Supporting communities create their own FAIR definitions}\label{sec:methods_template}

As demonstrated by the existing amount of FAIR assessment tools and their heterogeneous results~\cite{wilkinson2022apples} different communities use the FAIR principles as a common framework to recommend different established good practices. For example, by using different PID strategies, open licenses, versioning schemes,  metadata standards, etc. 

Creating these conceptual definitions requires communities to first describe, in a structured and transparent manner, what they intend to assess before developing executable tests. To support this process we developed a conceptual requirements template~\cite{ostrails2025fairassessment}, which provides a standardised mechanism for documenting community-specific FAIR definitions. The template is publicly available and serves as a reusable starting point for communities wishing to develop FAIR-IF-compliant resources. The resulting community definitions are both human-readable and machine-actionable, supporting consistent implementation across assessment tools.

The template provides the narrative foundation from which technical assessment components can be developed. The document begins with a table of abbreviations and symbols used throughout the framework, including indicators that distinguish infrastructure-level responsibilities from submitter-level responsibilities, and generic metrics from specialised metrics. An introductory section provides background on the FAIR-IF framework and explains the purpose of the template. This is followed by a FAIR definition summary, where communities describe their high-level interpretation of each FAIR principle. 

We applied this template through a two-step collaborative process. First, we asked researchers from various European  Thematic Clusters, including Life Sciences (Elixir), Physics (ESCAPE and PaNOSC), and Social Sciences (SSHOC) to describe the types of Digital Objects commonly found in their repositories. Then, we applied the template with representatives from these communities to continuously refine their needs with regards to DO typologies and disciplines. The collected requirements enabled us to design a generic and extendable FAIR-IF, used to form a suitable framework for the DO types and specialisations. Where suitable generic metrics already existed (e.g., in platforms like FAIRsharing) we proposed to reuse or refine them, rather than creating new specialised metrics.

\section{Results}
This section reports on the main outcomes of our work. We first describe the FAIR assessment reference model in detail, realized by the FTR vocabulary and supported by a common API, validation tools and managing editors. Second, we overview the impact of our approach by providing an overview of the FAIR assessment tools and registries implementing our model, existing catalogs of metrics and tests, and how different communities have adapted tests and metrics to represent different types of DOs. 

\subsection{FAIR Assessment Reference Model}
\begin{figure}[t]
    \centering
    \includegraphics[width=\linewidth]{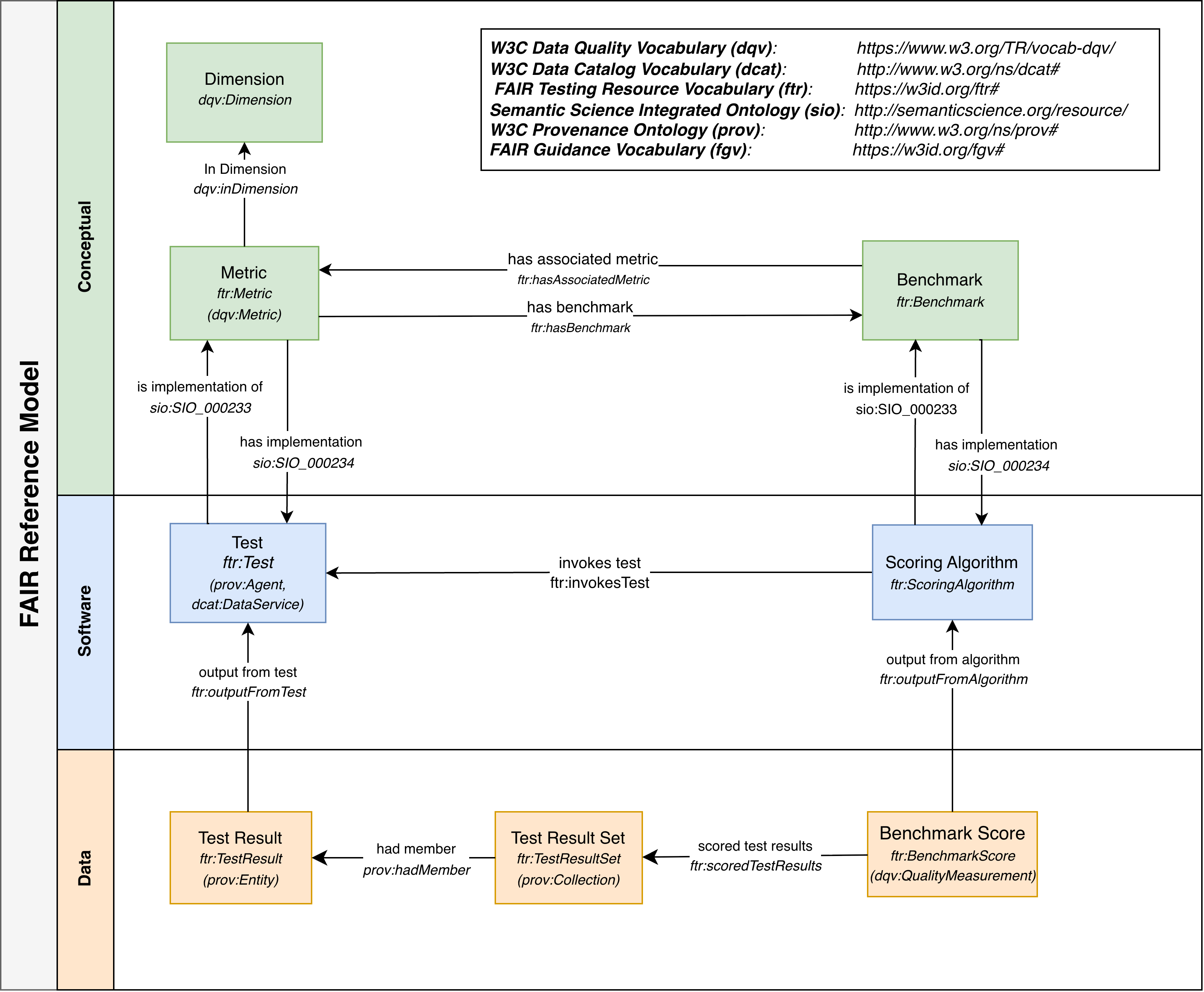}
    \caption{Main components of the FAIR assessment reference model and the relations between them}
    \label{fig:assessment_if}
\end{figure}

According to the requirements gathered with our methodology, FAIRness assessments must be flexible, reusable, and most importantly, transparent. Figure 1 shows an overview of our proposed reference model, divided in three main layers: the conceptual layer, which captures the definition of metrics and organizes them according to the dimension (i.e., FAIR principle) they belong to, the software layer (which contains the implementation details of a metric) and the data layer (which represent the test results). We describe each layer with its main components and rationale below. Namespaces of all reused standards and vocabularies are shown in Figure \ref{fig:assessment_if}.

\subsubsection{Conceptual layer}
As shown in the top of Figure \ref{fig:assessment_if}, the main component in the conceptual layer is the \emph{metric} (extending \emph{dqv:Metric}), a narrative description that a test must  implement. Metrics can be domain agnostic (i.e.., applicable to more than one DO, or a given domain), and they are categorized according to a \emph{dimension} (\emph{dqv:Dimension}), a ``high-level [...] conceptual objective criteria considered relevant to assess the quality of Digital Objects''~\cite{perego2024dcat},  which  usually corresponds to one of the FAIR principles. For example, a metric proposed by an organization may require that the affiliation of an author is defined in a dataset record (\url{https://doi.org/10.25504/FAIRsharing.99349b}). This  corresponds to the dimension  R1.2 (metadata is associated with provenance), since author affiliation serves as a primary component of  ``administrative provenance'', providing the institutional context and authority under which the research was conducted.

Metrics can be grouped in \emph{benchmarks} (\emph{ftr:Benchmark}), which are community-specific sets of metrics whose narrative describes how a community defines FAIR. Communities can choose the granularity of their benchmarks with respect to a subject area and DO type. This means that benchmarks may be agnostic of object type or subject area, or may be scoped as tightly as required by the benchmark authors.

Most of the components of this layer are grounded in the W3C Data Quality Vocabulary (DQV), as it provides a robust framework for representing metrics and their organization. 

\subsubsection{Software layer}
The middle part of Figure \ref{fig:assessment_if} depicts the two main components of the software layer. A \emph{test} (\emph{ftr:Test}, extending prov:Agent and dcat:DataService) is defined as a software component that implements a metric, and is executed by a FAIR assessment tool to generate a result. Tests are decoupled from metrics, since a metric may have multiple implementations (and interpretations) in different tests. For example, a metric may require that a dataset has a name and a description, but two different communities may implement their respective test implementations following their own community standards and naming conventions. For instance, one of the tests may look for a name in the record metadata using dcterms:title, a convention commonly used in bibliographic domain, while another test may look for schema:name, following the conventions for search engines \cite{Guha2016}. Both tests are correct in the context of their own communities, and it is out of the scope of this work to achieve their homogenization. Here we introduce a common representation so these nuances are easy to compare in a transparent manner.

The second component is the \emph{scoring algorithm} (\emph{ftr:ScoringAlgorithm}), which implements a benchmark to create community-specific value judgements on the outcomes of tests. Scoring algorithms specify the exact set of tests which are to be run by an assessment service together with the weights associated with each of the benchmark metrics. While not every FAIR assessment tool returns a score (some may use a letter grade or a badge), many of them do, reflecting compliance with FAIR according to the priorities established by their developers or a community. By decoupling test outputs from scores, we can transparently represent which tests are fulfilled and what is their weight in the final score. In this manner, scoring algorithms contextualise the sum of all test results for a Benchmark into a final quantitative result for an assessment.

\subsubsection{Data layer}
The final layer, depicted at the bottom of Figure \ref{fig:assessment_if}, describes the results obtained by FAIR assessment tools when running tests on a DO. The main component here is a \emph{test result} (\emph{ftr:TestResult}, extending prov:Entity), which represents the results from executing a test. Test results include provenance metadata and indicate whether a test failed, passed or it was indeterminate (i.e., it was not possible to run it, for instance due to internet connection issues). Test results can be grouped in \emph{test results sets}, e.g., when a tool runs a full suite representing a benchmark for a given DO. 
A \emph{benchmark score} is the output from a scoring algorithm, starting from a set of test results according to the indications of a benchmark. 

\begin{figure}[t]
    \centering
    \includegraphics[width=0.7\linewidth]{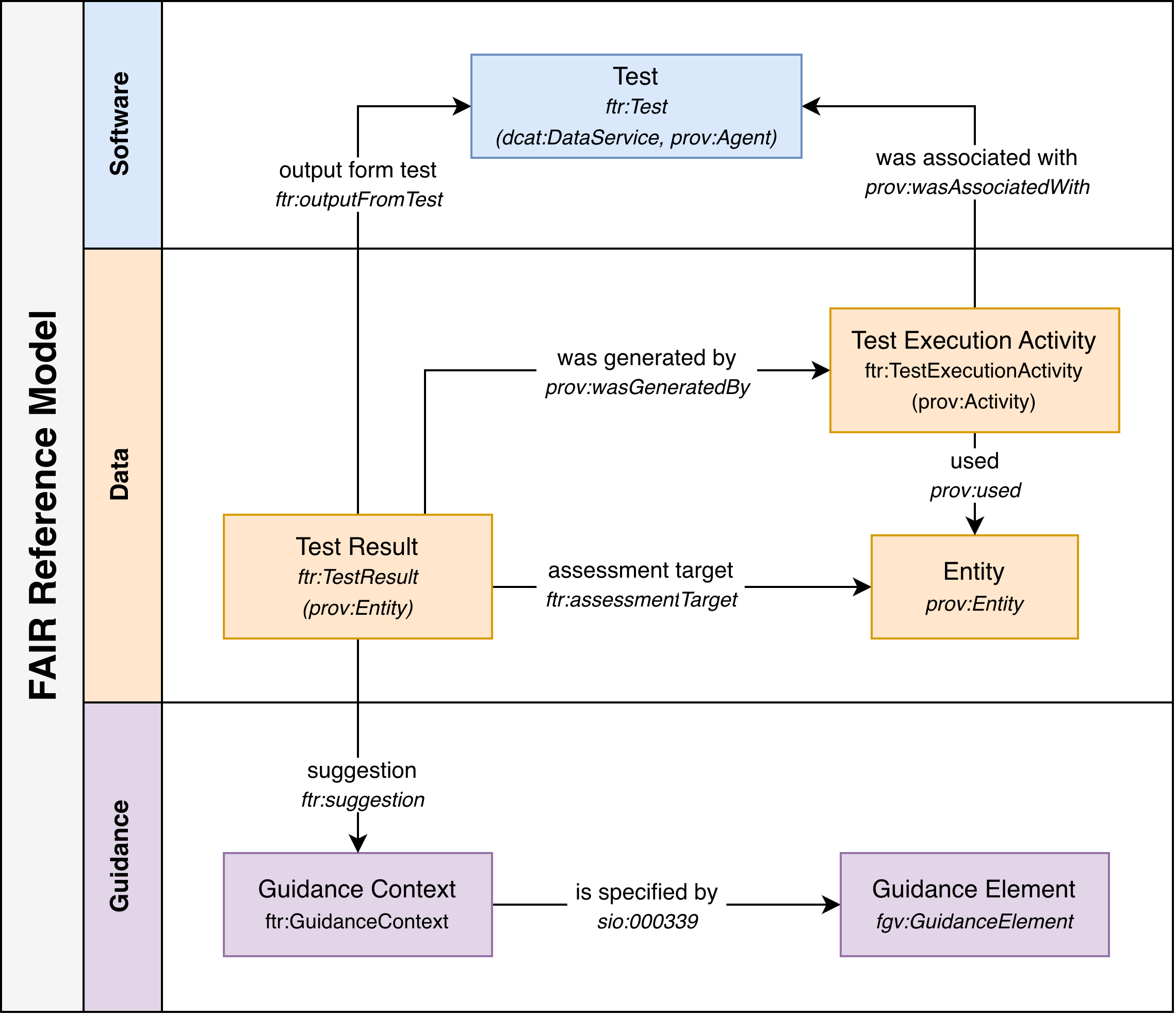}
    \caption{Provenance capture and link with guidance}
    \label{fig:prov}
\end{figure}

\paragraph{Capturing the provenance of test results.}
Figure \ref{fig:prov} shows a detailed view of the classes and properties used to capture the provenance of a test result, reusing the PROV-O ontology. A FAIR assessment tool may choose to run a test or a set of tests through a \emph{ftr:TestExecutionActivity} (a type of prov:Activity). When many tests are run, they are aggregated in a \emph{ftr:TestResultSet} (extending prov:Collection) which includes all test results as members. Each test result provides a link to the test they execute, the digital object being assessed and a description providing context on how the result was obtained. If a test failed, the result may include a description of the percentage of completion of the test result obtained, to qualify the results. For example, if a test verifies that six descriptive metadata fields are present in a metadata record, but only five out of six are found, the test may return failure with 83\% completion. 

\paragraph{Linking to guidance.}
As shown in the bottom of Figure \ref{fig:prov},  test results include a rationale explaining the outcome of a test or score, pointing to the corresponding guidance when appropriate. Guidance is represented with a \emph{guidance context} (\emph{ftr:GuidanceContext}), which may include specific actions points for users, according to the best practices defined in a \emph{guidance element}. For example, if a test result failed when checking that a digital object metadata record is described with a title and a description following the Dublin Core terms vocabulary, the guidance context may include what is the actionable recommendation for the DO according to the tool developer, while the guidance element may be the link to the best practice established by the community who authored the test.

\subsubsection{Reference Model Implementation, Support and REST API}
The FAIR assessment reference model is implemented through the FAIR Testing Resource Ontology (FTR:), using OWL semantics to define Linked Data representations of each component and the relationships between them. An overview of the complete reference model and its metadata is provided in the FTR specification (\url{https://w3id.org/ftr}). The model encompasses both component metadata and the data structures exchanged between code-level components, including individual test outputs, aggregated results from multiple tests, and provenance information describing each invocation. All components (i.e., metrics, tests, benchmarks, and algorithms) are described with detailed metadata, enabling their identification and description in both human and machine-readable formats. FTR components are instantiated (preferably) using the JSON-LD serialization~\cite{jsonld}. Examples of a test result, result set, test, metric, benchmark, and scoring algorithm in this format are provided in the online specification (see Code Availability for more information).

To facilitate the adoption and reuse of FTR components by developers and users, we have developed three authoring and validation tools. The first uses validation languages, such as SHACL~\cite{knublauch2017shacl}  and ShEx~\cite{prudhommeaux2014shex}, to verify the compliance of tests, metrics, and algorithms with FTR. The other two tools provide questionnaires and templates to guide users in reusing existing components from registries and creating new tests, metrics, and scoring algorithms. Further details on these tools are provided in Appendix \ref{app:support_tools}.

Finally, alongside the reference model, we defined a recommended REST API specification based on the OpenAPI 3 standard. A common API has proved valuable for adopters of the FAIR reference model, as both FAIR assessment tools and registries of tests and metrics typically expose their functionality through web services. It provides a consistent set of operations for interacting with the main components of the reference model. Appendix \ref{app:rest_api} provides further details and examples of the main supported API methods, including GET and POST operations.

\subsection{FAIR-IF Adoption}\label{sec:adoption}
We demonstrate the impact of our approach by showcasing the adoption of the proposed model over 1) FAIR assessment tools that cover a wide range of digital objects and domains; 2) Registries of tests and metrics; and 3) Catalogs of community tests and metrics adopted by different communities.

\subsubsection{FAIR Assessment Tools}
Table \ref{tab:fair-assessment-tools} shows an overview of the \textbf{nine tools} that have adopted the FTR model, including their name, the digital objects they are targeted for and a small description. These nine implementations demonstrate the adoption of the model for a wide range of digital objects. Generic tools like FAIR Champion, OpenAIRE Metadata Validator, F-UJI and FAIR Checker usually take as input a digital object record URL, and perform their tests with the metadata they are able to find. Their test collections and metrics belong to a variety of requirements derived from the different communities that motivated their creation. For example, FAIR Checker has been more widely used in the bioinformatics domain, while others like F-UJI have a stronger background in digital preservation.

Other tools are digital object specific, like FAIROs, RSFC, FOOPS!, PyFAT and DMP evaluation service. These tools also accept the URI of a digital record, but perform their tests according to community best practices and recommendations tailored for them specifically. For example, RSFC will accept a code repository URL and download it to check its conformance against the FAIR4RS principles ~\cite{barker2022fair4rs} (e.g., that a LICENSE file is present, that metadata files exist, etc.). 

\begin{table}[ht!]
\centering
\caption{Overview of FAIR assessment tools and their supported digital objects.}
\label{tab:fair-assessment-tools}
\small

\renewcommand{\arraystretch}{1.2}
\begin{tabularx}{\textwidth}{
    >{\raggedright\arraybackslash}p{0.15\textwidth}
    >{\raggedright\arraybackslash}p{0.15\textwidth}
    >{\raggedright\arraybackslash}X
}
\toprule
\textbf{Tool name} &
\textbf{DO supported} &
\textbf{Description} \\
\midrule

FAIR Champion \cite{fairchampion}  &
Multiple  &
The FAIR Champion (previously FAIR Evaluator~\cite{wilkinson2019evaluator}) is designed for any type of DO. It acts as an orchestrator of services, being able to invoke other test services implementing FTR and connecting to registries of tests and metrics like FAIRsharing~\cite{sansone2019fairsharing}. It has been used to assess thousands of records in social sciences and other domains. \\

\midrule

OpenAIRE Metadata Validator~\cite{openaireValidator}  &
Multiple  &

The OpenAIRE Metadata Validator evaluates metadata records associated with research outputs, including publications, datasets, software, and other research products, against the OpenAIRE Guidelines~\cite{openaireGuidelines}. These guidelines establish the minimum metadata requirements for records to be included in the OpenAIRE Graph~\cite{openaireGraph}, a large-scale scholarly communication infrastructure that aggregates millions of research-related digital objects from researchers and research organizations worldwide. Building on this validation framework, the tool has been extended with FAIR assessment capabilities.


\\

\midrule

F-UJI~\cite{devaraju2021fuji} &
Multiple / Datasets &
Web service to programatically assess FAIRness of research data objects based on metrics developed by the FAIRsFAIR project~\cite{Huber2025}. The EOSC EDEN Interoperable FAIR Assessment Service extends F-UJI with a fully implemented FTR output and an additional API compliant with the recommended API specification. This new API complements, rather than replaces, the existing F-UJI API. F-UJI has been used in many communities as a reference assessment tool for data. \\

\midrule

FAIR Checker \cite{gaignard2023fairchecker} &
Multiple &
Web-based tool designed to support scientists in automating FAIR assessments and improving the FAIRness of web-accessible life science resources. It is part of the ELIXIR Interoperability Platform's service portfolio and is listed in the European Open Science Cloud Roadmap. Built on semantic web technologies and W3C standards, it extracts the metadata embedded in web resources and validates them against recognized ontologies and community-driven profiles such as Bioschemas.  In the last year, FAIR-Checker performed an average of more than 50,000 FAIR metric evaluations per month. 
\\

\midrule

Ontology Pitfall Scanner for FAIR (FOOPS!)~\cite{garijo2021foops} &
Ontologies and vocabularies &
Tool designed to provide the means for researchers to assess whether a vocabulary or ontology conforms to best practices for publishing ontologies on the Web~\cite{Garijo2020}. FOOPS! is embedded in Linked Open Vocabularies~\cite{vandenbussche2017lov}, a registry with hundreds of ontologies. \\

\midrule

Research Software FAIRness Checker (RSFC)~\cite{rsfc} &
Code repositories, software &
Command-line tool and service adapting the FAIR Principles for Research Software~\cite{barker2022fair4rs} and the Research Software Metadata Guidelines~\cite{gruenpeter2024rsmd} as a set of executable tests. RSFC is embedded in other assessment tools like FAIROS~\cite{gonzalez2022fairos}, and has been used in hundreds of software quality pipelines~\cite{resqui2026}. \\

\midrule

FAIROs~\cite{gonzalez2022fairos} &
Research Objects &
FAIR assessment tool for Research Objects, as defined according to the RO-Crate specification~\cite{sefton2025rocrate}. It uses external tools such as F-UJI, FOOPS! and RSFC to assess datasets, ontologies and software. FAIROS is integrated in ROHub~\cite{palma2014rohub}, a registry with thousands of Research Objects. \\

\midrule

Data Management Plan (DMP) Evaluation Service\cite{ostrailsDmpEvaluationService}  &
Data management plans  &
Automated service  that takes a machine-actionable DMP (maDMP) as input and returns FTR-compliant test results indicating whether it meets a given set of requirements. It builds on the quality dimensions and evaluation framework for maDMPs proposed by Arnhold et al. \cite{arnhold2025quality}, and its tests implement metrics from a community-derived catalogue of 94 metrics \cite{miksa2026community}. The service is integrated with DPM platforms such as Argos \cite{papadopoulou2023argos}, the Data Stewardship Wizard (DSW) \cite{pergl2019dsw}, and DAMAP (Data Management Plan Automation and Planning) \cite{miksa2025damap}.
 \\

\midrule

PyFAT~\cite{ostpyfatapi} &
CMDI records  &
Tool designed to assess Component Metadata Infrastructure (CMDI)~\cite{clarinCMDI} records against community requirements. PyFAT provides guidance to explain what tests evaluate and to help users understand failed tests. Guidance elements are available from assessment results or separately, making it reusable by other applications and services to support improvements in the FAIRness of metadata. \\

\bottomrule
\end{tabularx}
\end{table}

\subsubsection{Registries of FAIR tests and metrics }

To ensure that communities are aware of the metrics and tests that already exist, we have extended \textbf{two different registries} to support the FTR representation, making them available to tool developers who want to share their metrics and tests with the community. These registries fall into two categories – those that store instances of conceptual components such as dimensions/principles, metrics and benchmarks (conceptual layer) and those that store instances of the software layer. 
Instances of conceptual level entities are deposited in the FAIRassist registry powered by FAIRsharing~\cite{fairsharing}, while storage and discovery of code level entities is achieved by the OSTrails Software Tools Registry (\url{https://tools.ostrails.eu/fdp-index/}) a registry built on the FAIR Data Point Index \cite{BoninoDaSilvaSantos2026}. This effort allows cross linking records between registries, and ensures that all the metrics and tests supported by the tools remain available, even when the service implementing them is not. 

\begin{figure}[t]
    \centering
    \includegraphics[width=\linewidth]{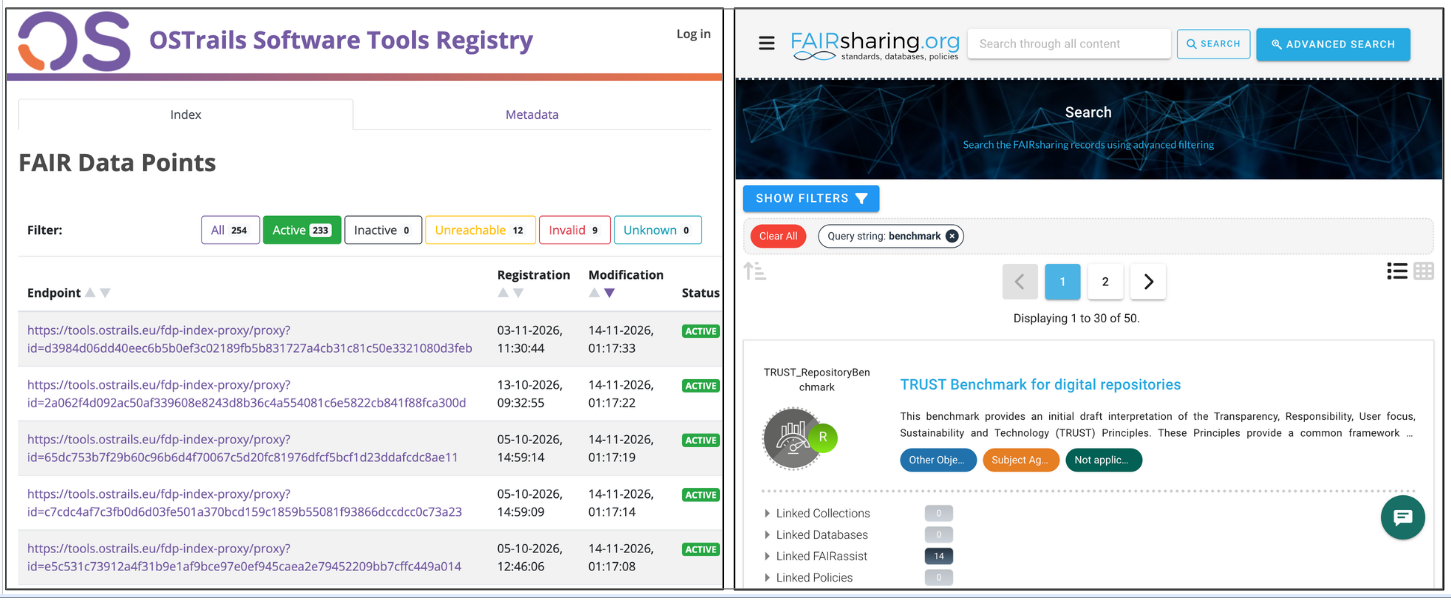}
    \caption{Overview of the registries for depositing tests (left, OSTrails Software Tools Registry) and metrics and benchmarks (right, FAIRsharing platform)}
    \label{fig:registries}
\end{figure}

Figure~\ref{fig:registries} provides an overview of the OSTrails Software Tools Registry (left), displaying a list of available tests, and the FAIRsharing platform (right), showing the details of an existing benchmark. To date, FAIRsharing hosts \textbf{14 registered benchmarks} comprising more than \textbf{200 metrics}, while the FDP Registry contains \textbf{over 230 active tests} implementing these metrics.


\subsubsection{Populating Catalogs of Community Tests and Metrics}

The Benchmarks available through FAIRAssist reflect the work leveraged within infrastructures and communities, including the Research Data Alliance (RDA), to develop definitions of FAIRness that evaluate the FAIR-enabling characteristics of resources and  databases themselves~\cite{ostrails2026fairbenchmark, ostrails2025lsri}. Many of these definitions were created using the conceptual requirements template described in our methodology and operationalised through the FTR to create a functional, automated assessment applicable both across disciplines and specifically within the life sciences. Out of the 14 existing benchmarks in FAIR Assist, we illustrate our approach with four relevant community benchmarks, as well as two benchmarks that are specific to digital objects. A summary is presented in Table \ref{tab:benchmarks}.

\paragraph{Benchmark for Institutional Repository Datasets \cite{FAIRsharingInstitutionalRepositoryDatasets2026}.}  Benchmark developed collaboratively by FAIRsharing and the Oxford Research Archive  as part of the University of Oxford's University Research Practice Programme, with review and refinement by the UK Reproducibility Network (UKRN)~\cite{lister2026firm}. Community review involving eight UK institutions resulted in a transparent, community-governed definition of FAIR for institutional repository datasets that distinguishes between FAIR-enabling capabilities provided by the repository and FAIR characteristics dependent on depositor-supplied metadata. This benchmark demonstrates how our approach can be applied to datasets deposited in generalist institutional repositories, irrespective of discipline.

\paragraph{Consortium of European Social Science Data Archives (CESSDA) Benchmark~\cite{FAIRsharingCESSDACatalogue2026}.} The CESSDA Data Catalogue aggregates study-level metadata from the service providers of the CESSDA and presents it through a single search interface (\url{https://datacatalogue.cessda.eu/}). Records are harvested from providers' OAI-PMH endpoints and expressed in DDI Codebook (DDI 2.5) XML~\cite{ddiCodebook2012} . The research objects assessed here are the harvested study-level metadata records rather than the underlying datasets or the repositories that hold them. DDI 2.5 record is a deeply nested XML document, and its semantics depend on element position, attributes and controlled-vocabulary references. Generic tests therefore tend to fail, or give uninformative results, when applied to it. To address this, the CESSDA community defined a set of specialised metrics through the conceptual requirements template described in Section \ref{sec:methods_template}. Each metric states what a DDI 2.5 record must contain to satisfy a given FAIR principle, for example where persistent identifiers, access conditions, licence statements, and citation and provenance information appear in the XML structure.

\paragraph{European Synchrotron Radiation Facility (ESRF) Benchmark~\cite{ostrails2026esrf}.} Benchmark that assesses ESRF dataset metadata quality. It is of primary utility for the ESRF Data Catalogue  managers and users (\url{https://data.esrf.fr/}). This benchmark coordinates the FAIR assessment of ESRF dataset metadata. Metrics selected support FAIR assessment based on DataCite DOI metadata~\cite{DataCite2026}.

\paragraph{Life Science Repositories and Knowledge Bases Benchmark~\cite{fairsharing548e5f}.} Benchmark that uses FAIRsharing to assess the FAIR-enabling qualities of life science repositories registered there (i.e. repositories and repositories and knowledge bases). It is of primary utility for researchers wishing to choose an appropriate life science repository to submit their data, database managers and the Research Data Management community generally, including any role that requires a high-level evaluation of the alignment of a repository with FAIR. Life science repositories are highly variable and individual datasets from disparate research areas within the life sciences cannot be easily assessed using a single benchmark. Therefore, rather than using a life science dataset as input for this benchmark, the FAIRsharing URL/DOI should be provided. 

\paragraph{Research Software Benchmark~\cite{rsfcFair4rsBenchmark}.} Benchmark specific for Research Software in code repositories following the FAIR4RS principles~\cite{barker2022fair4rs}, based on existing work translating FAIR4RS into metrics~\cite{ChueHong2025_metrics} and the Research Software Metadata Guidelines for end users~\cite{rsmdGuidelines}. The benchmark is designed for code repositories, enacting the best practices in the entire project, not just by looking at metadata files.

\paragraph{Semantic artefact benchmark~\cite{foopsBenchmark}.} Benchmark tailored towards assessing the compliance of semantic artefacts (ontologies, vocabularies, thesaurus) according to the FAIR principles. The benchmark collects metrics associated with best practices reported in the literature~\cite{Garijo2020}. Like the Research Software Benchmark, compliance is addressed by assessing the metadata included in an ontology record, as well as the practices followed in their availability (persistence, versioning, documentation) and compliance with existing standard vocabularies.

To browse the full list of available benchmarks we refer the reader to FAIR assist (\url{https://fairassist.org/registry/table?principle=The+FAIR+Principles}). Note that other benchmarks may be maintained by communities or organizations outside the FAIRassist registry enabled for them. For example, the DMP Evaluation service and OpenAIRE maintain catalogs of the benchmarks and metrics used in their own infrastructure~\cite{miksa2026community}.

\begin{table}[t]
\centering
\caption{An overview of four illustrative community benchmarks, and two digital object specific benchmarks}
\label{tab:benchmarks}

\footnotesize
\renewcommand{\arraystretch}{1.3}

\begin{tabularx}{\textwidth}{
    >{\raggedright\arraybackslash}X
    >{\centering\arraybackslash}p{0.18\textwidth}
    >{\raggedright\arraybackslash}p{0.25\textwidth}
    >{\raggedright\arraybackslash}p{0.25\textwidth}
}
\toprule
\textbf{Benchmark Name} &
\textbf{Number of associated metrics} &
\textbf{Domain} &
\textbf{Supported DO} \\
\midrule

Institutional Repository Datasets & 27 & Any & Repository (datasets)\\

CESSDA & 9 & Social Sciences & Datasets\\

ESRF & 16 & Physics & Datasets\\

Life Science Repositories and Knowledge Bases  & 40 & Life Sciences & Repository (datasets)\\

Research Software & 23 & Any & Source code repositories \\

Semantic Artefacts & 24 & Any & Ontologies and Vocabularies\\

\bottomrule
\end{tabularx}
\end{table}


\section{Discussion}

Transparency in testing is key to achieve trust in FAIR assessment, both from the perspective of any organization conducting assessments and of the individuals responsible for the DOs being evaluated.  The reference model presented here attempts to bring transparency to every aspect of FAIR assessment, including harmonized and comprehensive descriptions of what the expectations are (through well-documented and public metrics and benchmarks), how they are going to be tested (well-documented testing code and scoring algorithms), and what the outcome was (test results, their provenance and guidance); all of this in a platform-independent manner. As demonstrated by our implementations, every component can be registered in a curated registry to make it searchable, and reusable to other communities. 

Furthermore, contextually-aware testing is also required to ensure that different communities are able to define FAIRness in a manner that works best for them, rather than relying exclusively on generic tests that may not adequately reflect their practices or requirements. Our approach establishes an open process for authoring and registering community-specific metrics, benchmarks, and tests, and for integrating them into established assessment platforms such as FAIR Champion, FOOPS!, F-UJI or the FAIR Checker, where they can be run alongside the legacy more general tests for FAIRness. As shown in Section \ref{sec:adoption}, our technical developments have been exercised with expert communities representing domain-specific and national data infrastructures, showcasing how the reference model and tooling is indeed usable and extensible for different domains and types of DOs. 

An additional advantage of our approach is that, when following the FTR specification, test descriptions may be exposed individually as independent web services, following the same API. This allows orchestrator services like FAIR Champion to compose new benchmarks on demand by invoking the tests exposed by other FAIR assessment tools. We expect this capability to facilitate FAIR assessment adoption by both users and intelligent systems, such as agents, to support and guide users according to their DOs. 

\paragraph{Limitations.}  

We describe two main limitations. First, the experience with users has confirmed that defining FAIR assessment requirements can be challenging, both conceptually and technically. Newcomers may find it difficult to articulate or reach agreement on their FAIRness expectations in a structured manner. Furthermore, mapping those generally narrative expectations onto strictly defined components such as individual metrics  and benchmarks may be challenging, even for more experienced users.  The tooling described here attempts to embed the FAIR assessment authoring process into environments that are familiar to our target audience, such as the Data Stewardship Wizard~\cite{pergl2019dsw},  and spreadsheets- based templates (see Annex \ref{app:support_tools}). These tools facilitate the selection and combination of existing tests to match specific assessment requirements, as well as the development of new tests to address expectations not covered by existing metrics and benchmarks.

Second, our framework ensures transparency, indicating that test results can be compared using the same vocabulary and according to the same metrics, benchmarks and algorithms. However, there still may be nuances, depending on how a conceptual metric is interpreted by different test developers or communities. For example, two communities may adopt
 the same metric requiring a DO to have a persistent identifier, while implementing tests that check compliance against different identifier schemas. In such cases, there is a risk where a test (and metric) may pass depending on the tool used to assess a digital object. Harmonizing the interpretation and implementation of individual tests is beyond the scope of this work, but the mechanisms, registries and curation used to create common community tests and metrics may be used to facilitate convergence.

\section{Conclusions \& Future Work}
In this work we have presented a FAIR interoperability framework and a reference model to aid transparent comparison of test results, metrics and FAIR scores. We have described the collaborative process followed to develop the reference model and the FTR ontology, as well as our engagement with different research communities to capture their requirements and expectations for FAIR assessment. 

The impact and applicability of our approach are demonstrated through nine reference implementations (including FAIR Champion, FAIR Checker, FOOPS!, and FAIROs), its adoption by two registries of tests and metrics (FAIRsharing and the OSTrails Fair Data Point), and six illustrative benchmarks covering a variety of domains and DOs, including datasets, software, ontologies and repositories.

Beyond harmonizing FAIR assessment, the FAIR-IF marks an important step towards shifting assessment from a judgemental exercise to a constructive process of continuous improvement. By linking transparent and reproducible test results to actionable guidance, it enables assessment tools to move beyond simply reporting FAIRness scores and actively support users and organizations in improving the FAIRness of their DOs.

Future work will focus on two main areas. First, while we have established mechanisms for gathering, populating and curating tests and metrics for different communities, establishing  governance bodies and collaboration mechanisms to ensure test maintenance and adoption remains an area of future work. 
Second, many tests now provide guidance with suggestions for users and organizations to improve the FAIRness of their records. Automating these suggestions by making them actionable is an area of future work for many assessment tools.

\section*{Data Availability}

No data is shared as part of this article.

\section*{Code Availability}

\paragraph{FAIR Testing Resource Ontology, Validation Schemas and REST API}
\begin{itemize}
    \item Code: \url{https://github.com/OSTrails/FAIR_testing_resource_vocabulary}
    \item Licence: Apache 2.0
    \item Implementation and examples: \url{https://w3id.org/ftr#}
\end{itemize}

\subsection*{FAIR Assessment Implementation tools}

\paragraph{FAIR Champion}
\begin{itemize}
    \item Code: \url{https://github.com/markwilkinson/FAIR-Champion}
    \item Licence: MIT
    \item Implementation: \url{https://w3id.org/FAIR-Champion}
\end{itemize}

\paragraph{OpenAIRE Metadata validator}
\begin{itemize}
    \item Code: \url{https://code-repo.d4science.org/MaDgIK/openaire-ostrails-api/}
    \item Licence: Apache 2.0
    \item Implementation: \url{https://beta.validator.openaire.eu/}
\end{itemize}

\paragraph{F-UJI}
\begin{itemize}
    \item Code: \url{https://github.com/pangaea-data-publisher/fuji}
    \item Licence: MIT
    \item Implementation: \url{https://www.f-uji.net/}
\end{itemize}

\paragraph{FAIR Checker}
\begin{itemize}
    \item Code: \url{https://github.com/IFB-ElixirFr/fair-checker}
    \item Licence: MIT
    \item Implementation: \url{https://fair-checker.france-bioinformatique.fr/}
\end{itemize}

\paragraph{FOOPS!}
\begin{itemize}
    \item Code: \url{https://github.com/oeg-upm/fair_ontologies}
    \item Licence: Apache 2.0
    \item Implementation: \url{https://w3id.org/foops}
\end{itemize}

\paragraph{RSFC}
\begin{itemize}
    \item Code: \url{https://github.com/oeg-upm/rsfc}
    \item Licence: MIT
    \item Implementation: \url{https://rsfc.linkeddata.es/}
\end{itemize}

\paragraph{FAIROs}
\begin{itemize}
    \item Code: \url{https://github.com/oeg-upm/FAIR-Research-Object}
    \item Licence: Apache 2.0
    \item Implementation: \url{https://w3id.org/FAIROS/}
\end{itemize}



\paragraph{DMP Evaluation Service}
\begin{itemize}
    \item Code: \url{https://github.com/OSTrails/DMP-Evaluation-Service}
    \item Licence: MIT
    \item Implementation: \url{https://ostrails-dmp-evaluation.arisnet.ac.at}
\end{itemize}

\paragraph{pyFAT}
\begin{itemize}
    \item Code: \url{https://github.com/knaw-huc/ost-pyfat-api}
    \item Licence: MIT
    \item Implementation: \url{https://pyfat.sd.di.huc.knaw.nl/docs}
\end{itemize}

\subsection*{Registries}
\paragraph{FAIRsharing}
\begin{itemize}
    \item Code: \url{https://github.com/FAIRsharing/fairsharing.github.io}
    \item Licence: AGPL-3.0
    \item Implementation: \url{https://fairsharing.org/}
\end{itemize}

\paragraph{FAIRassist}
\begin{itemize}
    \item Code: \url{https://github.com/FAIRsharing/FAIRassist-App}
    \item Licence: AGPL-3.0
    \item Implementation: \url{https://fairassist.org/registry/}
\end{itemize}

\paragraph{OSTrails FDP Test Index}
\begin{itemize}
    \item Code: \url{https://github.com/FAIRDataTeam/FAIRDataPoint}
    \item Licence: MIT
    \item Implementation: \url{https://tools.ostrails.eu/fdp-index/}
\end{itemize}

\subsection*{FAIR-IF Supporting tools}

\paragraph{FAIR Assessment Authoring Tool}
\begin{itemize}
    \item Code: \url{https://github.com/OSTrails/proxy-service-authoring-tool}
    \item Licence: CC0 Universal
    \item Implementation: \url{https://ostrails-fair.fair-wizard.com/wizard/dashboard}
\end{itemize}

\paragraph{FAIR Assessment Record Validator}
\begin{itemize}
    \item Code: \url{https://github.com/pabloalarconm/FAIR-assessment-record-validator}
    \item Licence: CC0 Universal
\end{itemize}

\paragraph{Generic Benchmark Algorithm Editor}
\begin{itemize}
    \item Code: \url{https://github.com/OSTrails/benchmark-form}
    \item Licence: Apache 2.0
\end{itemize}

\paragraph{Scoring Algorithm Validation}
\begin{itemize}
    \item Code: \url{https://github.com/cessda/cessda.benchmark-assessment-algorithm-helpers/tree/main}
    \item Licence: Apache 2.0
\end{itemize}

\section*{Acknowledgements}
The authors thank all participants who provided feedback in the online discussion leading to the FTR representation. In addition, special thanks to Ana Iglesias Molina for her help and feedback on the manuscript.

\section*{Funding}
This work was supported by the OSTRAILS project, from the European Union’s Horizon Europe framework programme under grant agreement No. 101130187.

\appendix


\section{FAIR Reference Model: Support tools}\label{app:support_tools}
Table \ref{tab:fair-reference-tools} shows an overview of each supporting tool, together with the main layer of the reference model it addresses and the target audience.  First, SHACL and ShEx schema representations were created for the components of the reference model and the test/algorithm outputs. These representations can be used to validate compliance with the metadata and data models’ minimal requirements. To avoid requiring adopters to manually apply these schemas, a SHACL validation service has been developed, returning a structured validation detailing any schema violations.

The second supporting tool is the FAIR assessment authoring tool, a questionnaire-based service implemented through the Data Stewardship Wizard interface and deployed by FAIR Wizard that is designed to collect the required metadata for registration of metrics and tests, propagating them to the appropriate repositories and registries. 

The final supporting tool is a template and editor for helping communities define scoring algorithms in a transparent manner. The template uses Google Sheets to collect metadata corresponding to provenance metadata; the tests that will be executed and their weights; and formulae for interpreting the weighted outputs from tests and associating these with guidance (see \url{https://w3id.org/ftr/algorithm_template}). The result is validated and produced following the FTR specification.

\begin{table}[b]
\centering
\caption{Supporting tools for the different layers of the FAIR Reference Model.}
\label{tab:fair-reference-tools}

\footnotesize
\renewcommand{\arraystretch}{1.3}

\begin{tabularx}{\textwidth}{
    >{\raggedright\arraybackslash}p{0.23\textwidth}
    >{\raggedright\arraybackslash}p{0.20\textwidth}
    >{\raggedright\arraybackslash}p{0.16\textwidth}
    >{\raggedright\arraybackslash}X
}
\toprule
\textbf{Tool name} &
\textbf{Addresses reference model layer} &
\textbf{Target audience} &
\textbf{Brief description} \\
\midrule

FTR RDF validator service &
Data, Software, Conceptual &
Tool developer &
SHACL and ShEx schema representations for validating RDF files of FTR model components, along with a validation service. \\

\midrule

FAIR Assessment authoring tool &
Conceptual &
Community / user &
A step-by-step wizard to group metrics into benchmarks, based on existing definitions. \\

\midrule

Scoring algorithm wizard &
Software &
Community / user &
A web template for designing a scoring algorithm based on a set of metrics and tests. \\

\bottomrule
\end{tabularx}
\end{table}

\section{FAIR Reference Model: REST API} \label{app:rest_api}
In addition to the reference model, which dictates how metrics, tests and assessment results should be described, we defined a recommended REST API specification using the OpenAPI3 standard. Having a common API proved useful for the adopters of the FAIR reference model (both FAIR assessment tools and registries of tests and metrics tend to expose their functionality as web services) as it provides a common set of operations over the main components of the reference model. There are two types of operations applicable to the components of the FAIR Reference Model:
\begin{enumerate}
    \item GET calls intended to retrieve information about components (e.g. tests, metrics, etc.). As shown in Table \ref{tab:get-api-calls}, each of the methods will return metadata of the artifact in JSON-LD, following the FTR specification.
    
    \item POST calls intended to trigger the execution of an activity (such as a test or an algorithm). All post requests must submit a JSON body with the resource to assess as shown in code snippet in Figure \ref{fig:snippet_post}. Table 3 shows an overview of the main methods and parameters expected by POST requests. 
\end{enumerate}

\begin{figure}[htbp]
\centering
\begin{verbatim}
{ 
 "resource_identifier": "https://w3id.org/example#" 
} 
\end{verbatim}
\caption{JSON representation of the body of a POST request to assess a resource (identified by its URL).}
\label{fig:snippet_post}
\end{figure}
 
\begin{table}[t]
\centering
\caption{Specification of GET API calls.}
\label{tab:get-api-calls}

\small
\renewcommand{\arraystretch}{1.3}

\begin{tabularx}{\textwidth}{
    >{\raggedright\arraybackslash}p{0.12\textwidth}
    >{\raggedright\arraybackslash}p{0.12\textwidth}
    >{\raggedright\arraybackslash}X
}
\toprule
\textbf{Method} &
\textbf{Parameter} &
\textbf{Expected result} \\
\midrule

\texttt{/tests/} &
\texttt{testid} &
A list with all the test identifiers supported by the tool. When an ID is provided, a DCAT record in JSON-LD is returned. \\

\midrule

\texttt{/benchmarks/} &
\texttt{bmid} &
A list with all the benchmark identifiers supported by the tool. When an ID is provided, a DCAT record in JSON-LD is returned. \\

\midrule

\texttt{/metrics/} &
\texttt{mid} &
A list with all the metric identifiers supported by the tool. When an ID is provided, a DCAT record in JSON-LD is returned. \\

\midrule

\texttt{/algorithms/} &
\texttt{aid} &
A list with all the algorithm identifiers supported by the tool. When an ID is provided, a DCAT record in JSON-LD is returned. \\

\bottomrule
\end{tabularx}
\end{table}

In some cases, FAIR assessments may require inspecting multiple large resources. This is, for example, the case when assessing Research Objects. In such situations, the API may not immediately return the test results in JSON-LD format. Instead, it returns a JSON response with the following information:

\begin{verbatim}
{
  "ticket_id": "<ID of the response>"
}
\end{verbatim}

In this case, the API returns an HTTP status code 202 (Accepted), indicating that the assessment request has been successfully created. Additionally, the response header Location contains a link where the results will be available once generated.

An OpenAPI template specification for the reference model is available online in the main FTR code repository including examples and method calls.

\begin{table}
\centering
\caption{Specification of POST API calls.}
\label{tab:post-api-calls}

\small
\renewcommand{\arraystretch}{1.3}

\begin{tabularx}{\textwidth}{
    >{\raggedright\arraybackslash}p{0.18\textwidth}
    >{\raggedright\arraybackslash}p{0.12\textwidth}
    >{\raggedright\arraybackslash}X
}
\toprule
\textbf{Method} &
\textbf{Parameter} &
\textbf{Expected result} \\
\midrule

\texttt{/assess/test/} &
\texttt{testid} &
A document compliant with the FTR, representing the Test Result output of the test identified by \texttt{testid} on the digital object provided as the value of \texttt{resource\_identifier}. \\

\midrule

\texttt{/assess/algorithm/} &
\texttt{algoid} &
A document compliant with the FTR, representing a Test Result Set containing the output of the test(s) specified in the definition of the Algorithm identified by \texttt{algoid}, applied to the digital object provided as the value of \texttt{resource\_identifier}. \\

\bottomrule
\end{tabularx}
\end{table}


\begin{thebibliography}{10}




\bibitem{wilkinson2016fair}
Wilkinson, M. D., Dumontier, M., Aalbersberg, I. J. J., Appleton, G., Axton, M., Baak, A., Blomberg, N., Boiten, J.W., Bonino da Silva Santos, L., Bourne, P. E., Bouwman, J., Brookes, A. J., Clark, T., Crosas, M., Dillo, I., Dumon, O., Edmunds, S., Evelo, C. T., Finkers, R., Gonzalez-Beltran, A., Gray, A. J. G., Groth, P., Goble, C., Grethe, J. S., Heringa, J., 't Hoen, P. A. C., Hooft, R., Kuhn, T., Kok, R., Kok, J., Lusher, S. J., Martone, M. E., Mons, A., Packer, A. L., Persson, B., Rocca-Serra, P., Roos, M., van Schaik, R., Sansone, S.A., Schultes, E., Sengstag, T., Slater, T., Strawn, G., Swertz, M. A., Thompson, M., van der Lei, J., van Mulligen, E., Velterop, J., Waagmeester, A., Wittenburg, P., Wolstencroft, K., Zhao, J. \& Mons, B.
The FAIR Guiding Principles for scientific data management and stewardship. \emph{Sci. Data} \textbf{3}, 160018 (2016). \url{https://doi.org/10.1038/sdata.2016.18}

\bibitem{gentemann2021tops}
Gentemann, C. L., Crawford, S., Ivey, Y., Murphy, K., Baynes, K., Ramachandran, R., Ward, K., Lynnes, C. \& Maskey, M.
TOPS: Transform to OPen Science. \emph{Zenodo} (2021). \url{https://doi.org/10.5281/zenodo.5338571}

\bibitem{eosc2024sria}
Horizon Europe Co-programmed Partnership for the European Open Science Cloud (EOSC).
Strategic Research and Innovation Agenda (SRIA) of the European Open Science Cloud (EOSC), Version 1.3. \emph{Zenodo} (2024). \url{https://doi.org/10.5281/zenodo.17582648}

\bibitem{openaireFairData}
OpenAIRE.
How to Make Your Data FAIR. \emph{OpenAIRE}. \url{https://www.openaire.eu/how-to-make-your-data-fair}. (accessed 2026).

\bibitem{mons2017}
Mons, B., Neylon, C., Velterop, J., Dumontier, M., Bonino da Silva Santos, L. O. \& Wilkinson, M. D.
Cloudy, increasingly FAIR; revisiting the FAIR Data guiding principles for the European Open Science Cloud. \emph{Inf. Serv. Use} \textbf{37}, 49--56 (2017). \url{https://doi.org/10.3233/ISU-170824}

\bibitem{chuehong2022fair4rs}
Chue Hong, N. P., Katz, D. S., Barker, M., Lamprecht, A. L., Martinez, C., Psomopoulos, F. E., Harrow, J., Castro, L. J., Gruenpeter, M., Martinez, P. A., Honeyman, T., Struck, A., Lee, A., Loewe, A., van Werkhoven, B., Jones, C., Garijo, D., Plomp, E., Genova, F., Shanahan, H., Leng, J., Hellström, M., Sandström, M., Sinha, M., Kuzak, M., Herterich, P., Zhang, Q., Islam, S., Sansone, S. A., Pollard, T., Atmojo, U. D., Williams, A., Czerniak, A., Niehues, A., Fouilloux, A. C., Desinghu, B., Goble, C., Richard, C., Gray, C., Erdmann, C., Nüst, D., Tartarini, D., Ranguelova, E., Anzt, H., Todorov, I., McNally, J., Moldon, J., Burnett, J., Garrido-Sánchez, J., Belhajjame, K., Sesink, L., Hwang, L., Tovani-Palone, M. R., Wilkinson, M. D., Servillat, M., Liffers, M., Fox, M., Miljković, N., Lynch, N., Martinez Lavanchy, P., Gesing, S., Stevens, S., Martinez Cuesta, S., Peroni, S., Soiland-Reyes, S., Bakker, T., Rabemanantsoa, T., Sochat, V., Yehudi, Y. \& RDA FAIR4RS WG.
FAIR Principles for Research Software (FAIR4RS Principles). \emph{Zenodo} (2022). \url{https://doi.org/10.15497/RDA00068}

\bibitem{wilkinson2025fairworkflows}
Wilkinson, S. R., Aloqalaa, M., Belhajjame, K., Crusoe, M. R., de Paula Kinoshita, B., Gadelha, L., Garijo, D., Gustafsson, O. J. R., Juty, N., Kanwal, S., Khan, F. Z., Köster, J., Peters-von Gehlen, K., Pouchard, L., Rannow, R. K., Soiland-Reyes, S., Soranzo, N., Sufi, S., Sun, Z., Vilne, B., Wouters, M. A., Yuen, D. \& Goble, C.
Applying the FAIR Principles to computational workflows. \emph{Sci. Data} \textbf{12}, 328 (2025). \url{https://doi.org/10.1038/s41597-025-04451-9}

\bibitem{garijo2021foops}
Garijo, D., Corcho, O. \& Poveda-Villalón, M.
FOOPS!: An Ontology Pitfall Scanner for the FAIR Principles. In \emph{Proceedings of the ISWC 2021 Posters, Demos and Industry Tracks}, CEUR Workshop Proceedings, vol. 2980 (2021). \url{https://ceur-ws.org/Vol-2980/paper321.pdf}.


\bibitem{Jacobsen2020}
Jacobsen, A., de Miranda Azevedo, R., Juty, N., Batista, D., Coles, S., Cornet, R., Courtot, M., Crosas, M., Dumontier, M., Evelo, C. T., Goble, C., Guizzardi, G., Hansen, K. K., Hasnain, A., Hettne, K., Heringa, J., Hooft, R. W. W., Imming, M., Jeffery, K. G., Kaliyaperumal, R., Kersloot, M. G., Kirkpatrick, C. R., Kuhn, T., Labastida, I., Magagna, B., McQuilton, P., Meyers, N., Montesanti, A., van Reisen, M., Rocca-Serra, P., Pergl, R., Sansone, S.-A., Bonino da Silva Santos, L. O., Schneider, J., Strawn, G., Thompson, M., Waagmeester, A., Weigel, T., Wilkinson, M. D., Willighagen, E. L., Wittenburg, P., Roos, M., Mons, B. \& Schultes, E.
FAIR Principles: Interpretations and Implementation Considerations. \emph{Data Intell.} \textbf{2}, 10--29 (2020). \url{https://doi.org/10.1162/dint_r_00024}

\bibitem{krans2022fair}
Krans, N. A., Ammar, A., Nymark, P., Willighagen, E. L., Bakker, M. I., \& Quik, J. T. K. (2022). 
FAIR assessment tools: evaluating use and performance. 
\emph{NanoImpact} \textbf{27}, 100402 (2022).

\bibitem{wilkinson2022apples}
Wilkinson, M. D., Sansone, S.-A., Grootveld Marjan, Nordling, J., Dennis, R., \& Hecker, D.
FAIR Assessment Tools: Towards an 'Apples to Apples' Comparisons.
\emph{Zenodo} https://doi.org/10.5281/zenodo.7463421 (2022).

\bibitem{candela2024fair}
Candela, L., Mangione, D. \& Pavone, G. 
The FAIR Assessment Conundrum: Reflections on Tools and Metrics.
\emph{Data Sci. J.} \textbf{23} (2024).

\bibitem{wilkinson2019evaluator}
Wilkinson, M. D., Dumontier, M., Sansone, S.-A., Bonino da Silva Santos, L. O., Prieto, M., Batista, D., McQuilton, P., Kuhn, T., Rocca-Serra, P., Crosas, M., and Schultes, E. (2019).
Evaluating FAIR maturity through a scalable, automated, community-governed framework.
\textit{Scientific Data}, 6, Article 174.
\url{https://doi.org/10.1038/s41597-019-0184-5}

\bibitem{Andersen2024}
Andersen, J. (2024).
\textit{From Transparency of Knowledge Graphs to a General Framework for Defining Assessment Measures}.
Ph.D. thesis.
HAL, tel-04874933.
\url{https://theses.hal.science/tel-04874933/}

\bibitem{Huber2026}
Huber, R. (2026).
A Semantic Web Model for Standardizing FAIR Metrics and Assessment Results.
\textit{Data Science Journal}, 25(1).
\url{https://doi.org/10.5334/dsj-2026-030}

\bibitem{wolf2021workflows}
Wolf, M., Logan, J., Mehta, K., Jacobson, D., Cashman, M., Walker, A. M., Eisenhauer, G., Widener, P. \& Cliff, A.
Reusability First: Toward FAIR Workflows. 
In \emph{2021 IEEE International Conference on Cluster Computing (CLUSTER)} 444--455 (IEEE, 2021). doi: 10.1109/Cluster48925.2021.00053.

\bibitem{dunning2017fair}
Dunning, A. C., De Smaele, M. M. E. \& Böhmer, J. K.
Evaluation of data repositories based on the FAIR Principles for IDCC 2017 practice paper.
\emph{4TU.ResearchData}
https://doi.org/10.4121/uuid:5146dd06-98e4-426c-9ae5-dc8fa65c549f (2017).

\bibitem{wilkinson2018metrics}
Wilkinson, M. D., Sansone, S. A., Schultes, E., Doorn, P., Bonino da Silva Santos, L. O., \& Dumontier, M.
A design framework and exemplar metrics for FAIRness.
\emph{Sci. Data} \textbf{5}, 180118 (2018).

\bibitem{SoilandReyes2022}
Soiland-Reyes, S., Sefton, P., Crosas, M., Castro, L. J., Coppens, F., Fernández, J. M., Garijo, D., Grüning, B., La Rosa, M., Leo, S., et al. (2022).
Packaging research artefacts with RO-Crate.
\textit{Data Science}, pre-press, 1--42.
\url{https://doi.org/10.3233/DS-210053}

\bibitem{poveda2022lot}
Poveda-Villalón, M., Fernández-Izquierdo, A., Fernández-López, M. \& García-Castro, R.
LOT: An industrial oriented ontology engineering framework. \emph{Eng. Appl. Artif. Intell.} \textbf{111}, 104755 (2022). \url{https://doi.org/10.1016/j.engappai.2022.104755}

\bibitem{Ren2014}
Ren, Y., Parvizi, A., Mellish, C., Pan, J. Z., van Deemter, K., and Stevens, R. (2014).
Towards competency question-driven ontology authoring.
In: Presutti, V., d'Amato, C., Gandon, F., d'Aquin, M., Staab, S., and Tordai, A. (eds.),
\textit{The Semantic Web: ESWC 2014}, Lecture Notes in Computer Science, vol. 8465, pp. 752--767.
Springer, Cham.
\url{https://doi.org/10.1007/978-3-319-07443-6_50}

\bibitem{Musen2015}
Musen, M. A. (2015).
The Protégé project: A look back and a look forward.
\textit{AI Matters}, 1(4).
Association for Computing Machinery Special Interest Group in Artificial Intelligence, June 2015.
\url{https://doi.org/10.1145/2557001.25757003}

\bibitem{radulovic2015semquare}
Radulovic, F., García-Castro, R. \& Gómez-Pérez, A.
SemQuaRE -- An extension of the SQuaRE quality model for the evaluation of semantic technologies.
\emph{Comput. Stand. Interfaces} \textbf{38}, 101--112 (2015).
doi: 10.1016/j.csi.2014.09.001.

\bibitem{albertoni2020dqv}
Albertoni, R. \& Isaac, A.
Introducing the Data Quality Vocabulary (DQV).
\emph{Semantic Web} \textbf{12}, 81--97 (2020).

\bibitem{vanlieshout2024cat}
van Lieshout, N., Buys, M., Zamani, T., Rijsselberg, F. \& Märkälä, A.
Compliance Assessment Toolkit: Deliverable 2.2.
\emph{Zenodo}
https://doi.org/10.5281/zenodo.12683218 (2024).



\bibitem{perego2024dcat}
Perego, A. 
Data Catalog Vocabulary (DCAT) -- Version 3.
\emph{W3C Recommendation}
https://www.w3.org/TR/vocab-dcat-3/ (2024).

\bibitem{lebo2013provo}
Lebo, T., Sahoo, S., McGuinness, D., Belhajjame, K., Cheney, J., Corsar, D., Garijo, D., Soiland-Reyes, S., Zednik, S. \& Zhao, J.
PROV-O: The PROV Ontology.
\emph{W3C Recommendation}
https://www.w3.org/TR/prov-o/ (2013).

\bibitem{dumontier2014sio}
Dumontier, M., Baker, C. J. O., Baran, J., Callahan, A., Chepelev, L., Cruz-Toledo, J., Del Rio, N. R., Duck, G., Furlong, L. I., Keath, N., Klassen, D., McCusker, J. P.,
Queralt-Rosinach, N., Samwald, M., Villanueva-Rosales, N., Wilkinson, M. D. \& Hoehndorf, R.
The Semanticscience Integrated Ontology (SIO) for biomedical research and knowledge discovery.
\emph{J. Biomed. Semant.} \textbf{5}, 14 (2014).
doi: 10.1186/2041-1480-5-14.

\bibitem{openapi2025}
OpenAPI Initiative.
OpenAPI Specification.
\emph{OpenAPI Initiative}
https://spec.openapis.org/oas/latest.html (2025).

\bibitem{poveda2014oops}
Poveda-Villalón, M., Gómez-Pérez, A. \& Suárez-Figueroa, M. C.
OOPS! (OntOlogy Pitfall Scanner!): An on-line tool for Ontology Evaluation.
\emph{International Journal on Semantic Web and Information Systems (IJSWIS)} \textbf{10}, 7-34 (2014).
doi: 10.4018/ijswis.2014040102.

\bibitem{garijo2017widoco}
Garijo, D.
WIDOCO: A wizard for documenting ontologies. 
In \emph{The Semantic Web - ISWC 2017} 94-102 (Springer, 2017).
doi: 10.1007/978-3-319-68204-4\_9.

\bibitem{ostrails2025fairassessment}
Lister, A. \& Shepherdson, J.
OSTrails FAIR Assessment -- Conceptual Requirements. 
\emph{Zenodo} (2025). \url{https://doi.org/10.5281/zenodo.17901310}

\bibitem{knublauch2017shacl}
Knublauch, H. \& Kontokostas, D.
Shapes Constraint Language (SHACL).
\emph{W3C Recommendation}
https://www.w3.org/TR/shacl/ (2017).

\bibitem{prudhommeaux2014shex}
Prud'hommeaux, E., Labra Gayo, J. E. \& Solbrig, H.
Shape Expressions: An RDF validation and transformation language.
In \emph{Proceedings of the 10th International Conference on Semantic Systems (SEMANTiCS 2014)} 32-40 (ACM, 2014).
doi: 10.1145/2660517.2660523.

\bibitem{Guha2016}
Guha, R. V., Brickley, D., and Macbeth, S. (2016).
Schema.org: Evolution of structured data on the web.
\textit{Communications of the ACM}, 59(2), 44--51.
\url{https://doi.org/10.1145/2844544}

\bibitem{fairchampion}
Wilkinson, M. D.
FAIR Champion: An evolution of the FAIR Evaluator. GitHub repository (2026). \url{https://github.com/markwilkinson/FAIR-Champion}.

\bibitem{gonzalez2022fairos}
González, E., Benítez, A. \& Garijo, D.
FAIROs: Towards FAIR Assessment in Research Objects.
In \emph{Linking Theory and Practice of Digital Libraries} (eds Silvello, G. et al.) 68--80 (Springer International Publishing, 2022).
doi: 10.1007/978-3-031-16802-4\_6.

\bibitem{sansone2019fairsharing}
Sansone, S.-A., McQuilton, P., Rocca-Serra, P., Gonzalez-Beltran, A., Izzo, M., Lister, A. L., Thurston, M. \& the FAIRsharing Community.
FAIRsharing as a community approach to standards, repositories and policies.
\emph{Nat. Biotechnol.} \textbf{37}, 358--367 (2019).
doi: \url{https://doi.org/10.1038/s41587-019-0080-8}.

\bibitem{openaireValidator}
OpenAIRE.
OpenAIRE Metadata Validator. \url{https://beta.validator.openaire.eu}. (accessed 2026).

\bibitem{openaireGuidelines}
OpenAIRE.
OpenAIRE Guidelines. \url{https://guidelines.openaire.eu}. (accessed 2026).

\bibitem{openaireGraph}
Manghi, P., Atzori, C., Bardi, A., Baglioni, M., Dimitropoulos, H., La Bruzzo, S., Foufoulas, I., Mannocci, A., Horst, M., Iatropoulou, K., Kokogiannaki, A., De Bonis, M., Artini, M., Lempesis, A., Ioannidis, A., Manola, N., Principe, P., Vergoulis, T., \& Chatzopoulos, S.
OpenAIRE Research Graph Dataset. \emph{Zenodo} (2022). \url{https://doi.org/10.5281/zenodo.3516917}

\bibitem{devaraju2021fuji}
Devaraju, A. \& Huber, R.
An automated solution for measuring the progress toward FAIR research data. \emph{Patterns} \textbf{2}(11), 100370 (2021). 
\url{https://doi.org/10.1016/j.patter.2021.100370}

\bibitem{Huber2025}
Huber, R. (2025).
\textit{FAIRsFAIR Data Object Assessment Metrics} (Version 0.8).
Zenodo.
\url{https://doi.org/10.5281/zenodo.15045911}


\bibitem{gaignard2023fairchecker}
Gaignard, A., Rosnet, T., De Lamotte, F., Lefort, V. \& Devignes, M.-D.
FAIR-Checker: supporting digital resource findability and reuse with Knowledge Graphs and Semantic Web standards. \emph{J. Biomed. Semant.} \textbf{14}, 7 (2023). \url{https://doi.org/10.1186/s13326-023-00289-5}

\bibitem{Garijo2020}
Garijo, D., and Poveda-Villalón, M. (2020).
Best practices for implementing FAIR vocabularies and ontologies on the Web.
In \textit{Applications and Practices in Ontology Design, Extraction, and Reasoning}, pp. 39--54.
SAGE Publications.
\url{https://doi.org/10.3233/SSW200034}

\bibitem{vandenbussche2017lov}
P.-Y. Vandenbussche, G. A. Atemezing, M. Poveda-Villalon \& B. Vatant.
Linked Open Vocabularies (LOV): A gateway to reusable semantic vocabularies on the Web. \emph{Semantic Web} \textbf{8}(3), 437--452 (2017). 
\url{https://doi.org/10.3233/SW-160213}

\bibitem{rsfc}
Garijo, D. \& Montero, A.
Research Software FAIRness Checks (RSFC). GitHub repository. \url{https://github.com/oeg-upm/rsfc}. (accessed 2026).

\bibitem{barker2022fair4rs}
Barker, M., Chue Hong, N. P., Katz, D. S., Lamprecht, A.-L., Martinez-Ortiz, C., Psomopoulos, F., Harrow, J., Castro, L. J., Gruenpeter, M., Martinez, P. A. \& Honeyman, T.
Introducing the FAIR Principles for research software. \emph{Sci. Data} \textbf{9}, 622 (2022).
\url{https://doi.org/10.1038/s41597-022-01710-x}

\bibitem{ChueHong2025_metrics}
Chue Hong, N., Breitmoser, E., Antonioletti, M., Davidson, J., Garijo, D., Gonzalez-Beltran, A., Gruenpeter, M., Huber, R., Jonquet, C., Priddy, M., Shepeherdson, J., Verburg, M., and Wood, C. (2025).
\textit{D5.2 -- Metrics for automated FAIR software assessment in a disciplinary context} (Version 1.1).
Zenodo.
\url{https://doi.org/10.5281/zenodo.15535629}

\bibitem{jsonld}
Sporny, M., Longley, D., Kellogg, G., Lanthaler, M., Champin, P.-A., and Lindström, N. (2020).
\textit{JSON-LD 1.0}.
W3C Recommendation, November 2020.
\url{https://www.w3.org/TR/2020/SPSD-json-ld-20201103/}

\bibitem{gruenpeter2024rsmd}
Gruenpeter, M. 
D4.4 - Guidelines for recommended metadata standard for research software within EOSC (V1.0). \emph{Zenodo} (2024). 
\url{https://doi.org/10.5281/zenodo.10786147}

\bibitem{resqui2026}
The EVERSE project, Gal, T., Vuillaume, T., and Graf, K. (2026).
\textit{resqui} (Version 0.1.7) [Software].
MIT License.
\url{https://github.com/EVERSE-ResearchSoftware/QualityPipelines}


\bibitem{sefton2025rocrate}
Sefton, P., Ó Carragáin, E., Soiland-Reyes, S., Corcho, O., Garijo, D., Palma, R., Coppens, F., Goble, C., Fernández, J. M., Chard, K., Gomez-Perez, J. M., Crusoe, M. R., Eguinoa, I., Juty, N., Holmes, K., Clark, J. A., Capella-Gutierrez, S., Gray, A. J. G., Owen, S., Williams, A. R., Tartari, G., Bacall, F., Thelen, T., Ménager, H., Rodríguez-Navas, L., Walk, P., Whitehead, B., Wilkinson, M., Groth, P., Bremer, E., Castro, L. J., Sebby, K., Kanitz, A., Trisovic, A., Kennedy, G., Graves, M., Koehorst, J., Leo, S., Portier, M., Brack, P., Ojsteršek, M., Droesbeke, B., Niu, C., Tanabe, K., Miksa, T., La Rosa, M., Decruw, C., Czerniak, A., Jay, J., Serra, S., Siebes, R., de Witt, S., El Damaty, S., Lowe, D., Li, X., Gundersen, S., Radifar, M., Wittner, R., Woolland, O., De Geest, P., Fils, D., Wetzels, F., Sirvent, R., Miller, A., Emerson, J., Fucci, D., Kinoshita, B. P., Bąk, M., Hollunder, J., Weise, M., Bisht, V., Hiraki, T. N., Ulrichts, B., Falk, M., Chadwick, E., Bauer, D., Love, J., Adamidi, E., Moore, J., Schöbitz, L., Meier, A., Fuentes, J., Bainglass, E. \& Pataki, B. E.
RO-Crate Metadata Specification 1.2.0.
\emph{researchobject.org} (2025).
\url{https://doi.org/10.5281/zenodo.13751027}.

\bibitem{palma2014rohub}
Palma, R., Corcho, O., Gómez-Pérez, J. M., Mazurek, C. \& Hołubowicz, P.
ROHub -- A digital library for sharing and preserving research objects.
In \emph{Proceedings of the 11th International Conference on Preservation of Digital Objects (iPRES 2014)} (2014).


\bibitem{ostrailsDmpEvaluationService}
OSTrails.
DMP Evaluation Service: Tool for automated assessment of Data Management Plans.
\emph{GitHub repository}
\url{https://github.com/OSTrails/DMP-Evaluation-Service}
(2026).


\bibitem{arnhold2025quality}
Arnhold, L., Miksa, T. \& Staudinger, M.
Quality Dimensions and Evaluation Framework for Machine-Actionable DMPs. \emph{J. Data Inf. Qual.} \textbf{17}, Article 29 (2025). \url{https://doi.org/10.1145/3776555}

\bibitem{miksa2026community}
Miksa, T., Tabima Romero, A., Kontopidi, M. \& Papadopoulou, E.
Community Metrics and Automated Assessment of Machine-Actionable Data Management Plans. In \emph{Proceedings of the 30th International Conference on Theory and Practice of Digital Libraries (TPDL 2026)}, Faro, Portugal, September 22--25 (2026). In press.


\bibitem{papadopoulou2023argos}
Papadopoulou, E., Bardi, A., Kakaletris, G., Tziotzios, D., Manghi, P. \& Manola, N.  Data management plans as linked open data: exploiting ARGOS FAIR and machine actionable outputs in the OpenAIRE research graph. \emph{J. Biomed. Semant.} \textbf{14}, 17 (2023).
\url{https://doi.org/10.1186/s13326-023-00297-5}.

\bibitem{pergl2019dsw}
Pergl, R., Hooft, R., Suchánek, M., Knaisl, V. \& Slifka, J. Data Stewardship Wizard: A tool bringing together researchers, data stewards, and data experts around data management planning. \emph{Data Sci. J.} \textbf{18}, 59 (2019).
\url{https://doi.org/10.5334/dsj-2019-059}.

\bibitem{miksa2025damap}
Miksa, T., Stork, C., Hasani-Mavriqi, I., Molnar, D., Thaci, L. \& Futterer, V. Building a bridge to the future of machine-actionable DMP tools with DAMAP.
\emph{Cluster Forschungsdaten EXPO 2025} (TU Wien, 2025).
\url{https://doi.org/10.5281/zenodo.14781625}.

\bibitem{ostpyfatapi}
KNAW Humanities Cluster.
OSTrails-compliant API to pyFAT. GitHub repository (2026). \url{https://github.com/knaw-huc/ost-pyfat-api}. (accessed 2026).

\bibitem{clarinCMDI}
CLARIN ERIC.
CMDI: Component Metadata Infrastructure. \url{https://www.clarin.eu/content/cmdi-component-metadata-infrastructure}. (accessed 2026).


\bibitem{otoole2022astronomical}
O'Toole, S. \& Tocknell, J.
FAIR standards for astronomical data.
Preprint at https://doi.org/10.48550/arXiv.2203.10710
(2022).

\bibitem{savalle2020ivoa}
Savalle, R., Le Sidaner, P. \& Normand, J.
A New Reporting Web Application for IVOA Services Validation.
In \emph{Astronomical Data Analysis Software and Systems XXVII} (eds Ballester, P., Ibsen, J., Solar, M. \& Shortridge, K.)
\textbf{522}, 339 (2020).


\bibitem{ec2019dcatap}
European Commission.
EU Application Profile for DCAT2.
\emph{European Commission} (2019).


\bibitem{fairsharing}
FAIRsharing.
FAIRsharing: A curated resource on data and metadata standards, databases and policies. \url{https://fairsharing.org}. (accessed 2026).


\bibitem{BoninoDaSilvaSantos2026}
Bonino da Silva Santos, L. O., Burger, K., Kaliyaperumal, R., Suchánek, M., Slifka, J., and Wilkinson, M. (2026).
\textit{FAIR Data Point} (Version v1.22.3) [Computer software].
Zenodo.
\url{https://doi.org/10.5281/zenodo.24112913}

\bibitem{Sefton2021}
Sefton, P., Ó Carragáin, E., Soiland-Reyes, S., Corcho, O., Garijo, D., Palma, R., Coppens, F., Goble, C., Fernández, J. M., Chard, K., Gomez-Perez, J. M., Crusoe, M. R., Eguinoa, I., Juty, N., Holmes, K., Clark, J. A., Capella-Gutierrez, S., Gray, A. J. G., Owen, S., et al. (2021).
\textit{RO-Crate Metadata Specification 1.1.1} (Version 1.1.1).
Zenodo.
\url{https://doi.org/10.5281/zenodo.4541002}












\bibitem{ostrails2026fairbenchmark}
Lister, A. \& Sansone, S.A.
FAIR Benchmark -- Assistance for Repositories and Knowledgebases: Conceptual Requirements. \emph{Zenodo} (2026). \url{https://doi.org/10.5281/zenodo.21769643}

\bibitem{ostrails2025lsri}
Lister S.A. Sansone, A.
OSTrails FAIR Assessment -- LSRI - Conceptual Requirements. \emph{Zenodo} (2025). \url{https://doi.org/10.5281/zenodo.17901600}

\bibitem{FAIRsharingInstitutionalRepositoryDatasets2026}
FAIRsharing.org (2026).
\textit{FB -- Inst Repo Datasets: FAIR Benchmark -- Institutional Repository Datasets}.
FAIRsharing.
Last edited: October 5, 2026.
\url{https://doi.org/10.25504/FAIRsharing.e829b4}


\bibitem{lister2026firm}
Lister, A. \& Smith, D.
FAIR Institutional Repository Metrics (FIRM). \emph{UK Reproducibility Network} (2026). \url{https://www.ukrn.org/fair-institutional-repository-metrics-firm/}.



\bibitem{FAIRsharingCESSDACatalogue2026}
FAIRsharing.org (2026).
\textit{FB-CDC: FAIR Benchmark -- CESSDA Data Catalogue}.
FAIRsharing.
Last edited: October 19, 2026.
\url{https://doi.org/10.25504/FAIRsharing.e4d13f}


\bibitem{ddiCodebook2012}
DDI Alliance.
DDI-Codebook, Version 2.5. \emph{Data Documentation Initiative (DDI)} (2012). \url{https://ddialliance.org/ddi-codebook_v2.5}. (accessed 2026).



\bibitem{ostrails2026esrf}
Duyme, R.
FAIR Assessment – ESRF-PaNOSC Pilot - Conceptual Requirements. \emph{Zenodo} (2026). \url{https://doi.org/10.5281/zenodo.20703769} 


\bibitem{DataCite2026}
DataCite Metadata Working Group (2026).
\textit{DataCite Metadata Schema for the Publication and Citation of Research Data and Other Research Outputs} (Version 4.7).
DataCite e.V.
\url{https://doi.org/10.14454/28a4-kd32}

\bibitem{fairsharing548e5f}
FAIRsharing Team.
Benchmark. \emph{FAIRsharing}. \url{https://doi.org/10.25504/FAIRsharing.548e5f}.


\bibitem{rsfcFair4rsBenchmark}
Ontology Engineering Group (OEG).
FAIR4RS Benchmark: Research Software FAIRness Checker (RSFC). \emph{RSFC Documentation}. \url{https://w3id.org/rsfc/benchmark/FAIR4RS}. (accessed 2026).

\bibitem{rsmdGuidelines}
Gruenpeter, M., Granger, S., Monteil, A., Chue Hong, N., Breitmoser, E., Antonioletti, M., Garijo, D., González Guardia, E., Gonzalez Beltran, A., Goble, C., Soiland-Reyes, S., Juty, N., and Mejias, G. (2024).
\textit{D4.4 -- Guidelines for recommended metadata standard for research software within EOSC} (Version 1.0).
Zenodo.
\url{https://doi.org/10.5281/zenodo.10786147}

\bibitem{foopsBenchmark}
Garijo, D. \& Poveda-Villalón, M.
General Ontology Benchmark for FAIR Principles. \emph{FOOPS! Benchmark}, version 0.0.1. \url{https://w3id.org/foops/benchmark/ALL}. (accessed 2026).

\bibitem{fairsharing217dcb}
Ontology Engineering Group (OEG).
Semantic Artefact Benchmark. \emph{FAIRsharing}. \url{https://doi.org/10.25504/FAIRsharing.217dcb}.








\bibitem{fairos}
Ontology Engineering Group.
FAIROs: FAIR Assessment of Research Objects. GitHub repository. \url{https://w3id.org/FAIROS}. (accessed 2026).




\end{thebibliography}
\end{document}